\documentclass[aps,prl,reprint,superscriptaddress,longbibliography]{revtex4-2}

\usepackage{graphicx}
\usepackage{amsmath}
\usepackage{amssymb}
\usepackage{bm}
\usepackage{xcolor}
\usepackage{booktabs}
\usepackage{hyperref}

\begin{document}
	
	\title{Reconfigurable Electrodynamic Phase Sensing and Topological Mode Control in $n$\text{-doped InSb}/Dielectric Heterodimers at Terahertz Frequencies}
	
	\author{R. M. Abraham-Ekeroth}
	\email{mabraham@ifas.exa.unicen.edu.ar}
	\affiliation{Instituto de F\'{\i}sica Arroyo Seco, Universidad Nacional del Centro de la Provincia de Buenos Aires, Pinto 399, 7000 Tandil, Argentina}
	\affiliation{Centro de Investigaciones en F\'{\i}sica e Ingenier\'{\i}a del Centro de la Provincia de Buenos Aires (UNCPBA-CICPBA-CONICET), Pinto 399, 7000 Tandil, Argentina}
	\affiliation{Consejo Nacional de Investigaciones Cient\'{\i}ficas y T\'ecnicas (CONICET), Godoy Cruz 2290, C1425FQB, Ciudad Aut\'onoma de Buenos Aires, Argentina}
	
	\date{\today}

\begin{abstract}
	
Exploring coupled-dipole electrodynamics for sub-wavelength $n$-doped InSb/dielectric heterodimers under terahertz illumination, we uncover a regime of self-consistent near-field feedback and static magnetic control that turns index matching into a re-configurable mode-collapse mechanism. We formalize branch-cut-free phase sensitivity ($S_\phi$) and a phase figure of merit ($\mathrm{FoM}_\phi$) directly from the coupled near-field dipole response. Unlike dissipative absorption or noise-limited mechanical forces, these observables resolve sharp magnetic-activation thresholds accompanied by spectral linewidth narrowing. Combining analytical coupled-dipole theory with numerical evaluations across varying dielectric environments and magnetic fields, we identify singular $S_\phi$ ($> 3000$) and $\mathrm{FoM}_\phi$ spikes near index matching—where vanishing local dielectric contrast collapses coupled hybrid modes and forbidden gaps into a magnetically steerable single-particle channel—alongside multi-branch modal fingerprints for background medium  identification. Because this near-field feedback loop arises from intrinsic interparticle coupling rather than requiring a specific external illumination profile, the resulting mode collapse and magnetic steering remain robust across illumination geometries, opening avenues for phase-resolved biosensing, dynamic terahertz optoelectronics, and reconfigurable optical encoding.

\end{abstract}

\maketitle

\section{Introduction}
Terahertz (THz) metrology and active nanophotonics demand unconventional material platforms capable of dynamically steering electromagnetic wavefronts at the nanoscale. While noble metal nanostructures provide strong local field enhancements, their fixed plasmonic responses usually lack active tunability \cite{jiangactiveplasmonicsprinciples2018}. Semiconductor nanostructures such as doped indium antimonide (e.g. $n$-doped InSb or simply $n$-InSb,\cite{palikcoupledsurfacemagnetoplasmonopticphonon1976,chocholmagnetoopticalpropertiesinsb2016}), exhibiting magnetically tunable cyclotron frequencies and plasma resonances, offer a compelling pathway for active control \cite{abrahamekerothAnisotropicThermalMagnetoresistance2018,abraham-ekeroth_near-field_2026,moraditunabletammplasmon2026}. 

However, standard far-field absorption metrics in lossy environments suffer from severe background damping. Even though the surrounding media can be considered non-absorbing, nanoscale systems can present very low absorption and scattering rates, which makes them undetectable \cite{arslannanoantennasnanoradarsfuture2024}. Likewise, near-field observables can be weak without using highly focused electromagnetic fields \cite{novotnyvanwaalsoptical2008a,eismannnanoscalevectorialelectric2025}. Previous works have proposed mechanical observables such as the optical forces and torques exerted by light on the particles as good candidates to produce high signal-to-noise ratios \cite{reimannghzrotationoptically2018,abraham-ekeroth_thz_2025,abraham-ekeroth_near-field_2026}. Nonetheless, these opto-mechanical inductions are strongly reduced by Brownian fluctuations occurring at moderate temperatures, especially at close inter-particle gaps \cite{novotnyvanwaalsoptical2008a,dessupenhancementbrownianmotion2018,parkerOpticalMatterMachines2020}. To overcome these limitations, we formalize an analytical phase-sensing framework—defining a branch-cut-free phase sensitivity ($S_\phi$) and phase figure of merit ($\mathrm{FoM}_\phi$) directly from the coupled near-field response—that isolates sharp phase shifts without relying on intensity contrast or mechanical-force detection.

In this work, we demonstrate that pairing an active $n$-InSb nanoparticle with a passive dielectric element across a sub-wavelength gap establishes a recursive near-field feedback loop—the \textit{Ping-Pong} effect—that converts optical path length modulation into ultra-high-precision phase sensitivity ($S_\phi$). This mechanism arises from multiple dipole-dipole scattering between the particles. To isolate and exploit this phenomenon, we push coupled-dipole dimer theory into self-consistent feedback and index-matching regimes—deriving explicit analytical expressions for $S_\phi$, group delay ($\tau_g$), and $\mathrm{FoM}_\phi$—and pair these theoretical results with numerical evaluations to reveal how magnetic bias and dielectric contrast govern mode collapse, spectral narrowing, and multi-branch fingerprinting across terahertz environments.

\section{Theoretical Background: Coupled dipole moments}

The two schemes in Fig.~\ref{fig:1}a indicate the configurations under study. The general mechanical model for "static" dimers, namely without considering full dynamics, can also be found in Ref.~\cite{abraham-ekerothnumericalstudymagnetooptical2023}. As the particles considered in this work are much smaller than the working wavelengths, they can be roughly modeled by their dipolar response if they are not too close compared to the wavelength. The particles $1$ and $2$ are then represented by dipole moments $\vec p_{1}$-$\vec p_{2}$ respectively, which can be defined by 
\begin{align} 
	\vec p_{1} = \epsilon_0 \epsilon_{rb} \hat \alpha_1 \vec E_{eff,1}, \label{eq-dipole-p1} \\ 
	\vec p_{2} = \epsilon_0 \epsilon_{rb} \hat \alpha_2 \vec E_{eff,2} \label{eq-dipole-p2}
\end{align}
where we use the definitions of the "effective" fields acting on each particle, $\vec E_{eff,j}$, which are coupled by the Green tensor $\hat G$ \cite{novotnyprinciplesnanooptics2006} as
\begin{align}  
	\vec E_{eff,1} = \vec E_{0,1} + k^2_b \hat G \hat \alpha_2 \vec E_{eff,2}, \label{eq-Eeff1} \\ 
	\vec E_{eff,2} = \vec E_{0,2} + k^2_b \hat G \hat \alpha_1 \vec E_{eff,1}. \label{eq-Eeff2}
\end{align}
where $k_b = n_{rb} k_0$ and $k_0=\omega/c$ the vacuum wavenumber. where $\hat{G} \equiv \hat{G}(\vec{r}_n, \vec{r}_m; \omega)$ is the dyadic Green's tensor in free space, and $\hat{\alpha}_j$ represents the tensor polarizability of particle $j \in \{n, m\}$. The Green tensor is symmetric, i.e., $\hat G_{12} = \hat G_{21} \equiv \hat G$. Here, $\epsilon_0$ is the vacuum permittivity, $\vec E_{0,n}$ is the incident electric field at the dipoles' positions $\vec{r}_n$, $n=\{1,2\}$, and $\hat{\alpha}_n$ is the polarizability tensor that represents the particles, which includes the radiative corrections when it is expressed as follows \cite{albaladejoRadiativeCorrectionsPolarizability2010}:
\begin{equation}
	\label{eq-alpha}
	\hat \alpha = \left(\hat \alpha_{0,n}^{-1} - \frac{ik^3_b\hat I}{6\pi}\right)^{-1}
\end{equation}
where $\hat \alpha_0$ is the quasistatic polarizability, which for spherical dipolar particles can be given by
\begin{equation}
	\label{eq-alpha0}
	\hat \alpha_{0,n}^{-1} = \frac{1}{V_n} \left(\hat I/3 + [\hat \epsilon_{r,n} - \hat I]^{-1} 
	\right).
\end{equation}
where $V_n$ are the particle volumes and $\hat \epsilon_{r,n}$ their relative dielectric tensors. 
It is not difficult to show that, by using Eqs.~\ref{eq-Eeff1}-\ref{eq-Eeff2} into Eq.~\ref{eq-dipole-p1}, leads to the solution
\begin{align} 
	\label{eq-p1-solved} 
	\vec p_{1} = \epsilon_0 \epsilon_{rb}\hat F \left(\vec E_{0,1} + k^2_b \hat G \hat \alpha \vec E_{0,2}\right),
\end{align}
where $\hat F = \left(\hat{\alpha_1}^{-1} - k^4_b \hat G \hat \alpha_2 \hat G \right)^{-1}$. Inserting this into Eq.~\ref{eq-Eeff2} by means of def.~\ref{eq-dipole-p1}, we get
\begin{align} 
	\label{eq-p2-solved} 
	\vec p_{2} = \epsilon_0 \epsilon_{rb} \hat \alpha_2 \left(\vec E_{0,2} + \frac{k^2_b}{\epsilon_0 \epsilon_{rb}} \hat G \vec p_{1} \right). 
\end{align}

This is essentially the "substitution" method to solve the system Eqs.~\ref{eq-dipole-p1}-\ref{eq-dipole-p2} or, equivalently, Eqs.~\ref{eq-Eeff1}-\ref{eq-Eeff2}. 

A remarkable type of illumination to be used in the current framework consists of a superposition of two counter-propagating, left-handed circularly polarized (LCP) plane waves with the same intensity $I_0$   \cite{cameronopticalhelicityinterfering2014,edelsteinmagnetoopticalsterngerlachforces2019}, see Fig.~\ref{fig:1}a, namely,
\begin{equation}
	\label{eq-E0}
	\vec E_{0} = \frac{E_{0}}{\sqrt{2}}\left[\left(\mathbf{\check{x}}+i\mathbf{\check{y}}\right)e^{ik_0z}+\left(\mathbf{\check{x}}-i\mathbf{\check{y}}\right)e^{-ik_0z}\right].
\end{equation}
This standing-wave illumination field easily creates a total field with zero-average values of $\nabla |\vec{E}|^2$, $\vec{S}$, and $\nabla \times \vec{J}_{spin}$, where $\vec{E}$, $\vec{S}$, and $\vec{J}_{spin}$ are the electric, Poynting, and spin density field. In other words, this total field induces zero net force on an isotropic particle in the absence of a static magnetic field $\vec{B}$,  \cite{edelsteinmagnetoopticalsterngerlachforces2019}. Its total spin is always equal to zero, implying a null gradient force, while its helicity has a constant positive value, which implies a constant extinction force when $\vec{B}$ is on \cite{abraham-ekerothnumericalstudymagnetooptical2023}. 

The system model consists of a heterodimer illuminated by a THz plane wave. Particle 1 is a spherical $n$-InSb magnetoplasmonic sphere ($r_1 = 50\text{ nm}$), whose permittivity tensor $\mathbf{\epsilon}(B)$ is tuned via an external static magnetic field $B$ along the Voigt or Faraday geometry \cite{zvezdinmodernmagnetoopticsmagnetooptical1996}. Particle 2 is a dielectric or inclusion sphere ($r_2 = 25\text{--}50\text{ nm}$) with relative permittivity $\epsilon_{p2}$.

\section{Self-Consistent Feedback Model and Emergent Phase-Sensitive Variables}

\subsection{Self-Consistent Dipolar Feedback}

Note, however, that the coupled-dipoles' system in eqs.~ \ref{eq-dipole-p1}-\ref{eq-dipole-p2} or \ref{eq-Eeff1}-\ref{eq-Eeff2} can be solved by another interesting method, which is based on block-supermatrix inversion. To show that, we express Eqs.~\ref{eq-Eeff1}-\ref{eq-Eeff2} in "supermatrix" form
\begin{align} 
	\label{eq-superD-superEeff-superE0} 
	\begin{pmatrix} 
		\hat I & -k^2_b \hat G \hat \alpha_2  \\ 
		-k^2_b \hat G \hat \alpha_1 & \hat I 
	\end{pmatrix} \cdot 
	\begin{pmatrix} 
		\vec E_{eff,1}  \\ 
		\vec E_{eff,2} 
	\end{pmatrix} = 
	\begin{pmatrix} 
		\vec E_{0,1}  \\ 
		\vec E_{0,2} 
	\end{pmatrix}
\end{align}
Now if we call $\hat{\hat{D}}^{-1}$ and $\hat{\hat{E}}_{eff}$ the supermatrices on the left of Eq.~\ref{eq-superD-superEeff-superE0}, respectively, and $\hat{\hat{E}}_{0}$ that on the right, we can write $\hat{\hat{D}}^{-1} \cdot \hat{\hat{E}}_{eff} = \hat{\hat{E}}_{0}$, which leads to
\begin{align} 
	\label{eq-superEeff} 
	\hat{\hat{E}}_{eff} = \hat{\hat{D}} \cdot \hat{\hat{E}}_{0},
\end{align} 
where we define $\hat{\hat{D}} = \left(\hat{\hat{D}}^{-1}\right)^{-1}$ so that 
\begin{align} 
	\label{eq-superD} 
	\hat{\hat{D}} = \begin{pmatrix} 
		\hat D_{11} & \hat D_{12}   \\ 
		\hat D_{21}	& \hat D_{22}
	\end{pmatrix} 
\end{align}
where $\hat D_{11} = \hat I + k^4_b \hat G \hat \alpha_2 \hat F_2 \hat G \hat \alpha_1$, $\hat D_{12} = k^2_b \hat G \hat \alpha_2 \hat F_2$, $\hat D_{21} = k^2_b \hat F_2 \hat G \hat \alpha_1$, and  $\hat D_{22} = \hat F_2$, and $\hat F_2 = \left(\hat I - k^4_b \hat G \hat \alpha_1 \hat G \hat \alpha_2\right)^{-1}$, which are obtained from the supermatrix inversion. Now we go back to Eq.~\ref{eq-superEeff} to obtain the efficient fields as a function of the field incident on the particles (dipoles)
\begin{align} 
	\label{eq-superEeff12} 
	\vec E_{eff,1} = \hat D_{11} \cdot \vec E_{0,1} +  \hat D_{12} \cdot \vec E_{0,2} \\ 
	\vec E_{eff,2} = \hat D_{21} \cdot \vec E_{0,1} +  \hat D_{22} \cdot \vec E_{0,2} 
\end{align}
Using this explicit expansion into Eq.~\ref{eq-dipole-p1}, it leads straightforwardly to 
\begin{align} 
	\vec p_{1} = \epsilon_0 \epsilon_{rb} \hat \alpha_1 \vec E_{0,1} + \epsilon_0 \epsilon_{rb}k^2_b \hat \alpha_1 \hat G \hat \alpha_2 \hat F_2 \vec E_{0,2} + \nonumber \\
	+ \epsilon_0 \epsilon_{rb}k^4_b \hat \alpha_1 \hat G \hat \alpha_2 \hat F_2 \hat G \hat \alpha_1 \vec E_{0,1}
\end{align}
and a different expression for $\vec p_{2}$. However, we can appeal to the symmetry of the indices $1$ and $2$ for $n$ (interchangeability of indices) to make use of a second, equivalent block matrix inversion that leads to 
\begin{align} 
	\vec p_{2} = \epsilon_0 \epsilon_{rb} \hat \alpha_2 \vec E_{0,2} + \epsilon_0 \epsilon_{rb}k^2_b \hat \alpha_2 \hat G \hat \alpha_1 \hat F_1 \vec E_{0,1}+ \nonumber \\
	+ \epsilon_0 \epsilon_{rb}k^4_b \hat \alpha_2 \hat G \hat \alpha_1 \hat F_1 \hat G \hat \alpha_2 \vec E_{0,2}
\end{align}
where $\hat F_1 = \left(\hat I - k^4_b \hat G \hat \alpha_2 \hat G \hat \alpha_1 \right)^{-1}$.
These expressions together constitute a remarkable result to physically interpret the dipole-dipole interaction. Let's shorten the notation for conciseness. Defining $\vec{p}^\prime_{n} = \frac{\vec p_{n}}{\epsilon_0 \epsilon_{rb}}$, $\vec p^\prime_{n0} = \hat \alpha_n \vec E_{0,n}$, $\vec p^\prime_{nm} = k^2_b \hat \alpha_n \hat G \hat \alpha_m \hat F_m \vec E_{0,m}$, and 
\begin{align} 
\vec p^\prime_{nmn} &= k^4_b \hat \alpha_n \hat G \hat \alpha_m \hat F_m \hat G \hat \alpha_n \vec E_{0,n}, 
\label{eq:p_nmn_prime}
\end{align}
where $\hat F_n = \left(\hat I - k^4_b \hat G \hat \alpha_m \hat G \hat \alpha_n \right)^{-1}$, for $n,m = \left\{1,2\right\}$. Therefore, each dipole moment induced can be expressed as
\begin{align} 
	\vec p^\prime_{n} = \vec p^\prime_{n0} + \vec p^\prime_{nm} + \vec p^\prime_{nmn}
\end{align}
With the following interpretation: the first term is the isolated-like contribution to the net dipole, as if no interaction occurs with the other dipole. That term depends only on the field incident on the same dipole. The second term is the first-order interaction ($\sim k^2_b$) that comes from illuminating the second dipole and induce a contribution on the first one, mediated by $\hat G$. The last term comes from a second-order interaction ($\sim k^4_b$) between the dipoles that originates from the incident field on the first dipole that induces a contribution on the second and that in turn affects back to the first, mediated by $\hat G$ twice. A similar expansion can be found for the induced electric fields that shape $\vec E_{eff,n}$ \cite{dholakiacolloquiumgrippedlight2010}.

Regarding the illumination field, it is worth mentioning that the field given by eq.~\ref{eq-E0} is not strictly necessary to obtain the results shown below for the phase sensing phenomenon. Yet it avoids considering complex optical traps, also being homogeneous across space, which could help manipulate multiple nanoparticles under appropriate conditions \cite{edelsteinmagnetoopticalsterngerlachforces2019,abraham-ekeroth_near-field_2026}. 

\subsection{Isolation of Recursive Feedback Mechanical Observables}

To evaluate the mechanical influence of the infinite near-field back-and-forth scattering events (\textit{ping-pong} effect), we isolate the force ($\langle \vec{F}_{1,\text{fb}} \rangle$) and torque ($\langle \vec{N}_{1,\text{fb}} \rangle$) contributions depending explicitly on the recursive feedback operator $\hat{F}_2 = \left(\hat{I} - k_b^4 \hat{G}\hat{\alpha}_2\hat{G}\hat{\alpha}_1\right)^{-1}$. Defining the third-order feedback dipole as $\vec{p}_{121}' = k_b^4 \hat{\alpha}_1 \hat{G} \hat{\alpha}_2 \hat{F}_2 \hat{G} \hat{\alpha}_1 \vec{E}_{0,1}$ (eq.~\ref{eq:p_nmn_prime}), the isolated feedback force is written as:
\begin{equation}
	\begin{split}
		\langle \vec{F}_{1,\text{fb}} \rangle = \frac{1}{2} \mathrm{Re}\bigg\{ & \left( \vec{p}_{121}' \cdot \nabla \right) \vec{E}_{0,1}^* + \\
		& + k_b^2 \left( \vec{p}_{1,0}' \cdot \nabla \right) \left[ \hat{G}^* \hat{\alpha}_2^* \hat{F}_2^* \hat{G}^* \vec{p}_{1,0}^{\prime\ast} \right] \bigg\},
	\end{split}
	\label{eq:force_feedback}
\end{equation}
and the corresponding feedback-induced optical torque evaluates to:
\begin{equation}
	\begin{split}
		\langle \vec{N}_{1,\text{fb}} \rangle = \frac{1}{2} \mathrm{Re}\bigg\{ & \vec{p}_{121}' \times \vec{E}_{0,1}^* + \\
		& + k_b^2 \vec{p}_{10}' \times \left[ \hat{G}^* \hat{\alpha}_2^* \hat{F}_2^* \hat{G}^* \vec{p}_{1,0}^{\prime\ast} \right] \bigg\},
	\end{split}
	\label{eq:torque_feedback}
\end{equation}
Eqs.~\eqref{eq:force_feedback}--\eqref{eq:torque_feedback} confirm that mechanical feedback magnitudes ($\sim 10^{-19}\text{ N}$) are severely suppressed by higher-order spatial decay, falling far below thermal Brownian fluctuations ($\sim 100\text{ fN}$ for ambient temperatures $T \sim 293-300$ K at short gaps \cite{yannopapasfirstprinciplestheoryvan2007}). This reinforces the search for another electrodynamic observable such as the phase sensitivity ($S_\phi \propto \hat{F}_m^2$) as the primary observable of the recursive near-field coupling, which we explore further below.

 Physically, the active $n$-InSb sphere (particle 1) acts as an integrated near-field transducer. Because the passive partner (particle 2) re-scatters local fields back through the dyadic Green's function $\hat G$, the self-consistent moment $\vec p_1^{\text{total}}$ fully encodes the round-trip electrodynamic state of the heterodimer. Consequently, monitoring the phase retardation $\phi(\omega, B)$ solely through the active transducer channel provides a complete characterization of the coupled system, eliminating the need for independent readout of the passive element.

\subsection{Analytical sensitivity metrics}

To establish a rigorous foundation for the sensing capabilities of the magnetoplasmonic heterodimer, we decompose the second-order self-consistent interaction driven by counter-propagating THz waves. The rescaled electric dipole moment $\vec{p}_{nmn}'$ of particle $n$, mediated by particle $m$ via recursive near-field back-scattering, depends on the recursive internal feedback operator $\hat{F}_m$, capturing the infinite "ping-pong" near-field coupling.

\subsubsection{Absorption sensitivity ($S_{abs}$)}

This kind of sensitivity corresponds to far-field measures of the differential absorption efficiency (or cross-section), thus accounting for the effect of slightly varying the embedding medium. Further, it is defined with respect to particle 1 as reference, hence from $Q_{abs,1} = \frac{\sigma_{abs,1}}{A_p}$, with $A_p = \pi \left(R^2_1 + R^2_2\right)$, where $\sigma_{abs,1} = \frac{k_b}{\epsilon^2_0\epsilon^2_{rb}E^2_0} Im\left\{\vec p_1 \left(\hat \alpha^{-1}_{01}\vec p_1 \right)^* \right\}$, let us consider the dimensionless magnitude
\begin{align}
S_{abs} &= \frac{dQ_{abs,1}}{dn_{rb}} = \lim_{\Delta n_{rb} \to 0} \frac{Q_{abs,1}\left(n_{rb}+\Delta n_{rb}\right) - Q_{abs,1}\left(n_{rb}\right)}{\Delta n_{rb}}
\end{align}

\subsubsection{Phase Sensitivity ($S_\phi$)}

Let us assume a complex scalar projection detected along an analyzer axis $z=\breve{e}^\dagger \cdot \vec{p}_{nmn}' \in \mathbb{C}$. In polar form, $z = |z|e^{i\phi}$, where $\phi=arg\{z\}$ is the scalar near-field phase shift detected. Using the complex logarithm, $ln \{z\} = ln\{|z|\} + i\phi$, in such a way that
\begin{equation}
	\phi = \mathrm{Im}\left\{ \ln\left( \breve{e}^\dagger	 \cdot \vec{p}_{nmn}' \right) \right\} = \mathrm{arg}\left( \breve{e}^\dagger	 \cdot \vec{p}_{nmn}' \right).
\end{equation}
Beyond isolating the phase angle, this logarithmic definition circumvents branch-cut phase-wrapping artifacts inherent to inverse-trigonometric functions, providing a differentiable analytical framework to compute sensitivity metrics via standard chain-rule derivatives.

The differential phase sensitivity $S_\phi$ with respect to variations in the background refractive index $n_{\text{rb}}$ is obtained via the logarithmic derivative:
\begin{equation}
	S_\phi \equiv \frac{\partial \phi}{\partial n_{\text{rb}}} = \mathrm{Im}\left\{ \frac{1}{\breve{e}^\dagger	 \cdot \vec{p}_{nmn}'} \, \frac{\partial (\breve{e}^\dagger	 \cdot \vec{p}_{nmn}')}{\partial n_{\text{rb}}} \right\}.
	\label{eq:S_phi_def}
\end{equation}
Applying the product rule across Eq.~\ref{eq:p_nmn_prime}, the total derivative $\partial \vec{p}_{nmn}' / \partial n_{\text{rb}}$ separates into four distinct physical channels:
\begin{equation}
	\frac{\partial \vec{p}_{nmn}'}{\partial n_{\text{rb}}} = \vec{T}	_1 + \vec{T}	_2 + \vec{R}_G	 + \vec{R}_\alpha,
\end{equation}
where the individual vector components are defined as:
\begin{align}
	\vec{T}	_1 &= \frac{4}{n_{\text{rb}}} \vec{p}_{nmn}', \label{eq:T1} \\
	\vec{T}	_2 &= \frac{4}{n_{\text{rb}}} k_b^8 \, \hat{\alpha}_n \hat{G} \hat{\alpha}_m \hat{F}_m \left[ \hat{G} \hat{\alpha}_m \hat{G} \hat{\alpha}_n \right] \hat{F}_m \hat{G} \hat{\alpha}_n \vec{E}_{0,n}, \label{eq:T2} \\
	\vec{R}_G	 &= k_b^4 \hat{\alpha}_n \left( \frac{\partial \hat{G}}{\partial n_{\text{rb}}} \hat{\alpha}_m \hat{F}_m \hat{G} + \hat{G} \hat{\alpha}_m \hat{F}_m \frac{\partial \hat{G}}{\partial n_{\text{rb}}} \right) \hat{\alpha}_n \vec{E}_{0,n}, \\
	\vec{R}_\alpha &= k_b^4 \left( \frac{\partial \hat{\alpha}_n}{\partial n_{\text{rb}}} \hat{G} \hat{\alpha}_m \hat{F}_m \hat{G} \hat{\alpha}_n + \hat{\alpha}_n \hat{G} \frac{\partial \hat{\alpha}_m}{\partial n_{\text{rb}}} \hat{F}_m \hat{G} \hat{\alpha}_n \right. \nonumber \\
	&\quad \left. + \hat{\alpha}_n \hat{G} \hat{\alpha}_m \hat{F}_m \hat{G} \frac{\partial \hat{\alpha}_n}{\partial n_{\text{rb}}} \right) \vec{E}_{0,n},
\end{align}
where the derivatives of the recursive feedback operator $\hat{F}_m$ with respect to the background refractive index and frequency evaluate via the matrix chain rule as:
\begin{equation}
	\frac{\partial \hat{F}_m}{\partial n_{\text{rb}}} = \hat{F}_m \left[ \frac{\partial}{\partial n_{\text{rb}}} \left( k_b^4 \hat{G} \hat{\alpha}_m \hat{G} \hat{\alpha}_n \right) \right] \hat{F}_m
	\label{eq:deriv_nrb_F_m}
\end{equation}
Because $(\breve{e}^\dagger \cdot \vec{T}_1) / (\breve{e}^\dagger	 \cdot \vec{p}_{nmn}') = 4 / n_{\text{rb}} \in \mathbb{R}$, its imaginary part vanishes identically. The explicit analytical phase sensitivity simplifies to:
\begin{equation}
	S_\phi = \mathrm{Im}\left\{ \frac{\breve{e}^\dagger	 \cdot \left( \vec{T}	_2 + \vec{R}_G	 + \vec{R}_\alpha \right)}{\breve{e}^\dagger	 \cdot \vec{p}_{nmn}'} \right\} \quad [\mathrm{rad} \cdot \mathrm{RIU}^{-1}],
	\label{eq:S_phi_explicit}
\end{equation}
where \textit{RIU} stands for "refractive index unit", and arises as a consequence of the physical definition of the phase sensitivity as a rate of change with respect to the surrounding medium's optical density. Note that while $\vec{T}	_2$ carries a nominal prefactor of $k_b^8$, dividing by the dipole moment $\vec{p}_{nmn}' \propto k_b^4$ normalizes the effective interaction scaling to $k_b^4 \hat{F}_m$. Near a hybrid mode resonance where $\det(\hat{F}_m^{-1}) \to 0$, the quadratic term $\hat{F}_m^2$ inside $\vec{T}	_2$ acts as an electrodynamic feedback amplifier, providing the primary contribution to $S_\phi$.

\subsubsection{Electrodynamic Group Delay ($\tau_g$)}

The spectral phase dispersion or group delay $\tau_g = -d\phi / d\omega$ accounts for both kinematic retardation and resonant energy trapping. For an incident wave with wavevector $\vec{k}_b = (\omega n_{\text{rb}}/c) \breve{k}$ arriving at an arbitrary spatial position $\vec{r}_n$, the explicit frequency derivative of $\vec{p}_{nmn}'$ yields:
\begin{equation}
	\tau_g = -\frac{n_{\text{rb}}}{c} \left( \breve{k} \cdot \vec{r}_n \right) - \mathrm{Im}\left\{ \frac{\breve{e}^\dagger	 \cdot \left( \vec{D}_\alpha + \vec{D}_G + \vec{D}_F \right)}{\breve{e}^\dagger	 \cdot \vec{p}_{nmn}'} \right\},
	\label{eq:tau_g_explicit}
\end{equation}
where $\tau_{\text{kin}} = \frac{n_{\text{rb}}}{c} (\breve{k} \cdot \vec{r}_n)$ is the kinematic flight time, and the dispersion operator vectors are defined as:
\begin{align}
	\vec{D}_\alpha &= k_b^4 \left( \frac{\partial \hat{\alpha}_n}{\partial \omega} \hat{G} \hat{\alpha}_m \hat{F}_m \hat{G} \hat{\alpha}_n + \hat{\alpha}_n \hat{G} \frac{\partial \hat{\alpha}_m}{\partial \omega} \hat{F}_m \hat{G} \hat{\alpha}_n \right. \nonumber \\
	&\quad \left. + \hat{\alpha}_n \hat{G} \hat{\alpha}_m \hat{F}_m \hat{G} \frac{\partial \hat{\alpha}_n}{\partial \omega} \right) \vec{E}_{0,n}, \\
	\vec{D}_G &= k_b^4 \hat{\alpha}_n \left( \frac{\partial \hat{G}}{\partial \omega} \hat{\alpha}_m \hat{F}_m \hat{G} + \hat{G} \hat{\alpha}_m \hat{F}_m \frac{\partial \hat{G}}{\partial \omega} \right) \hat{\alpha}_n \vec{E}_{0,n}, \\
	\vec{D}_F &= k_b^4 \hat{\alpha}_n \hat{G} \hat{\alpha}_m \hat{F}_m \left[ \frac{\partial}{\partial \omega} \left( k_b^4 \hat{G} \hat{\alpha}_m \hat{G} \hat{\alpha}_n \right) \right] \hat{F}_m \hat{G} \hat{\alpha}_n \vec{E}_{0,n},
\end{align}
where, analogously to derivative~\ref{eq:deriv_nrb_F_m}, for the spectral derivative
\begin{equation}
	\frac{\partial \hat{F}_m}{\partial \omega} = \hat{F}_m \left[ \frac{\partial}{\partial \omega} \left( k_b^4 \hat{G} \hat{\alpha}_m \hat{G} \hat{\alpha}_n \right) \right] \hat{F}_m.
\end{equation}
\subsubsection{Phase Figure of Merit ($\mathrm{FoM}_\phi$)}

To benchmark the overall sensing performance, the phase Figure of Merit evaluates the product of phase sensitivity and resonant lifetime relative to the mode damping rate $\Gamma_\omega$:
\begin{align}
	\mathrm{FoM}_\phi &= \frac{S_\phi(\omega_{\text{res}}) \cdot \omega_{\text{res}}}{\Gamma_\omega} \equiv \frac{S_\phi(\lambda_{\text{res}}) \cdot \lambda_{\text{res}}}{\Gamma_\lambda} \label{eq:FoM_phi}  \\
	&=  \frac{1}{2} \, \omega_{\text{res}} \, S_\phi(\omega_{\text{res}}) \, \tau_g(\omega_{\text{res}}). \nonumber	
\end{align}
where $\Gamma_\omega$ [$\Gamma_\lambda$] is the spectral linewidth in the frequency [wavelength] spectrum, provided that $\Delta \omega \approx |\frac{d\omega}{d\lambda}|_{\lambda_{res}} \cdot \Delta \lambda$. Substituting Eq.~\ref{eq:S_phi_explicit} into Eq.~\ref{eq:FoM_phi} yields the unified analytical expression:
\begin{equation}
	\mathrm{FoM}_\phi = \frac{\omega_{\text{res}}}{\Gamma_\omega} \mathrm{Im}\left\{ \frac{\breve{e}^\dagger	 \cdot \left[ \vec{T}	_2(\omega_{\text{res}}) + \vec{R}_G	(\omega_{\text{res}}) + \vec{R}_\alpha(\omega_{\text{res}}) \right]}{\breve{e}^\dagger	 \cdot \vec{p}_{nmn}'(\omega_{\text{res}})} \right\}.
\end{equation}

Although direct mechanical observables generated by $\hat{F}_m$ (such as optical forces $\langle \vec{F} \rangle \sim 0.1-1 \text{pN}$ and optical torques $\langle \vec{N_{z}} \rangle \sim 0-10$ pN.nm) can be large compared to the room-temperature thermal noise floor for a few-nm gaps and particle sizes ($\sim 100\text{ fN}$)  \cite{yannopapasfirstprinciplestheoryvan2007,abraham-ekeroth_near-field_2026}, the electrodynamic phase fingerprint in Eq.~\eqref{eq:FoM_phi} experiences pure resonant amplification ($\hat{F}_m^2$). This ensures robust experimental detection via terahertz time-domain spectroscopy (THz-TDS).

\section{Numerical Results and Discussion}

While one can measure $S_{abs}$ (by the change in peak height/width) using standard spectroscopy in the FF, measuring the phase sensitivity ($S_{\phi}$) requires instruments that can "see" the timing of the wave, not just its power. The standard for this measurement would be THz Time-Domain Spectroscopy (THz-TDS) \cite{penkovterahertzspectroscopymethod2023,gezimatiterahertzimagingsensing2023}. Instead of measuring intensity, it measures the electric field $E(t)$ as a function of time. By performing a Fourier Transform on the pulse before and after it interacts with the sensor, one can extract the phase shift $\phi(\omega)$ directly. In particular, for the absorption, which is not plotted here, it is independent of the illumination type used in Fig.~\ref{fig:1}a.

Several tests were made varying the particle 2's material. It is worth mentioning that the best sensitivity was obtained when the second particle was also made of $n$-InSb (not shown in the current work). Because in that case the unperturbed polarizabilities ($\hat{\alpha}_1$ and $\hat{\alpha}_2$) share the exact same dispersion profile, their individual resonant frequencies lock together. This creates a degenerate, highly synchronized coupled system where the scattering and back-scattering cross-sections reinforce each other maximally. For application purposes though, let us assume the second particle as being made of a dielectric, generally different material than $n$-InSb, within relative permittivity values ranging from 1 to 6.

\subsection{Baseline Spectral Sensitivity}

\begin{figure}[htbp]
\centering
\includegraphics[width=8.5cm,keepaspectratio]{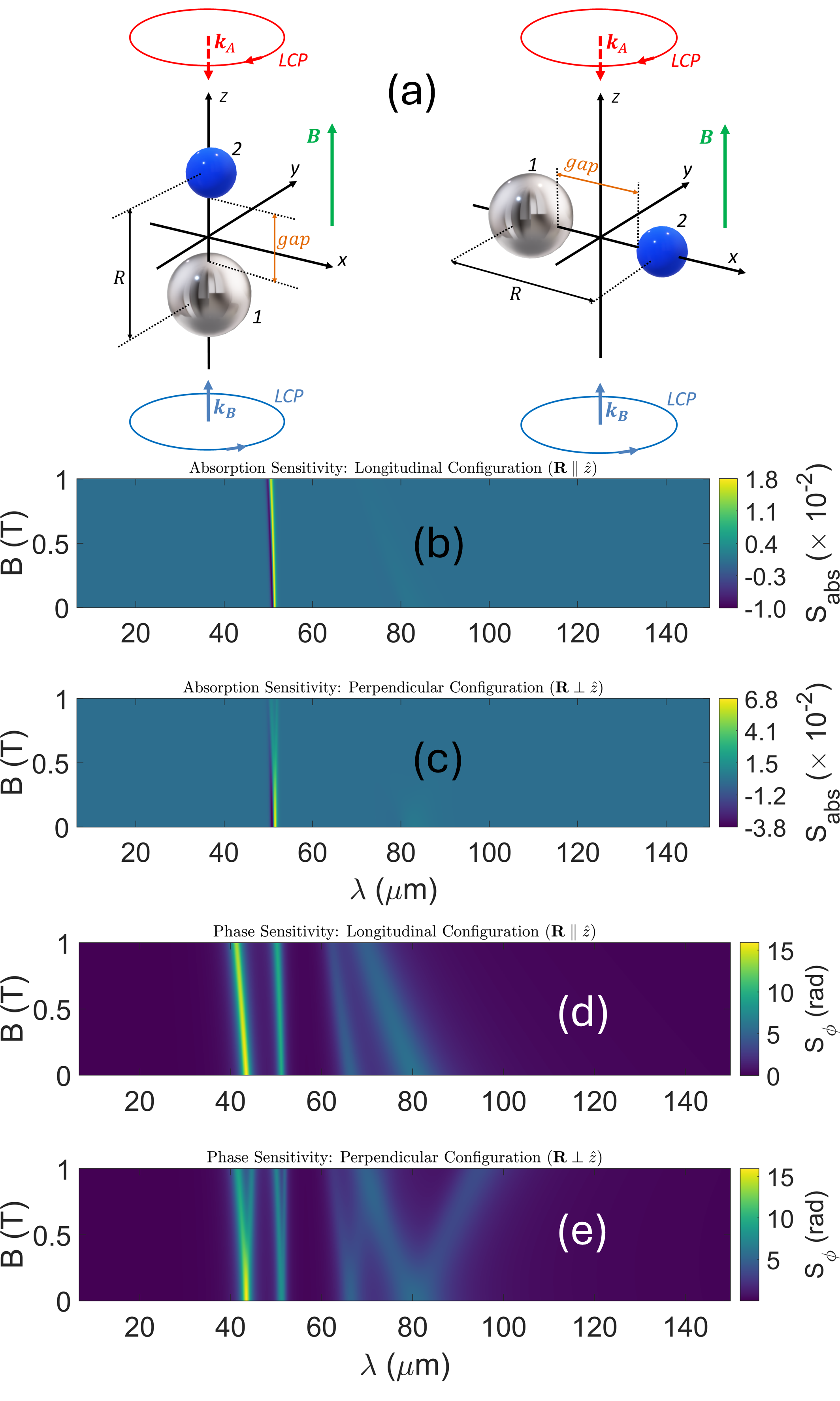}
\caption{(Color online) (a) Schematic representation of the active magneto-plasmonic heterodimer coupled across a sub-wavelength gap under terahertz standing-wave illumination and static magnetic field $B$. (a, left) Longitudinal [(a, right) perpendicular] configuration. (b-e) Spectral colormaps of the example $100-50$ nm $n$-InSb/Si$O_2$ heterodimer embedded in water  ($\epsilon_b \approx 1.77$), with $gap=10$ nm and illuminated in longitudinal, (b,d) [perpendicular, (c,e)] configuration (left [right] panel in a). (b-c) [d-e] Absorption [phase] sensitivity.}
\label{fig:1}
\end{figure}

For a $100\text{--}50\text{ nm}$ $n\text{-InSb}/\mathrm{SiO}_2$ heterodimer separated by a $10\text{ nm}$ gap in water ($\varepsilon_b \approx 1.77$), the colormaps in Figs.~\ref{fig:1}(b)--(e) contrast amplitude-based (differential absorption) and phase-based sensing observables across wavelength $\lambda$ and magnetic field $B$. The absorption sensitivity maps [Figs.~\ref{fig:1}(b) and (c)] display a narrow resonant feature near $\lambda \approx 50\text{ }\mu\mathrm{m}$ that shifts slightly with $B$, while the perpendicular configuration ($\vec{R} \perp \hat{z}$) exhibits a broader magnitude range and softer contrast than the longitudinal case ($\vec{R} \parallel \hat{z}$). However, the absorption sensitivity results tremendously low besides the fact that not all the system resonances can be distinguished. By contrast, the phase sensitivity maps [Figs.~\ref{fig:1}(d) and (e)] reveal sharp, high-amplitude ridges exceeding $15\text{ rad}$ around $\lambda \approx 40\text{--}50\text{ }\mu\mathrm{m}$, accompanied by broader dispersive branches across the mid-to-long terahertz range ($\lambda \approx 60\text{--}120\text{ }\mu\mathrm{m}$) that differ noticeably between parallel and perpendicular dimer orientations. This comparison highlights a key advantage of phase-resolved detection: near coupled plasmonic-dielectric resonances, rapid phase dispersion amplifies small refractive-index perturbations more strongly than dissipative absorption sensitivity alone, while the orientation between the interparticle axis $\vec{R}$ and the static bias field $\vec{B}$ modulates both mode hybridization and field-induced tuning. In other words, all the system modes appear to be tracked. 

\subsection{Magnetic Activation Thresholds and Spectral Narrowing}

\begin{figure}[htbp]
\centering
\includegraphics[width=8.5cm,keepaspectratio]{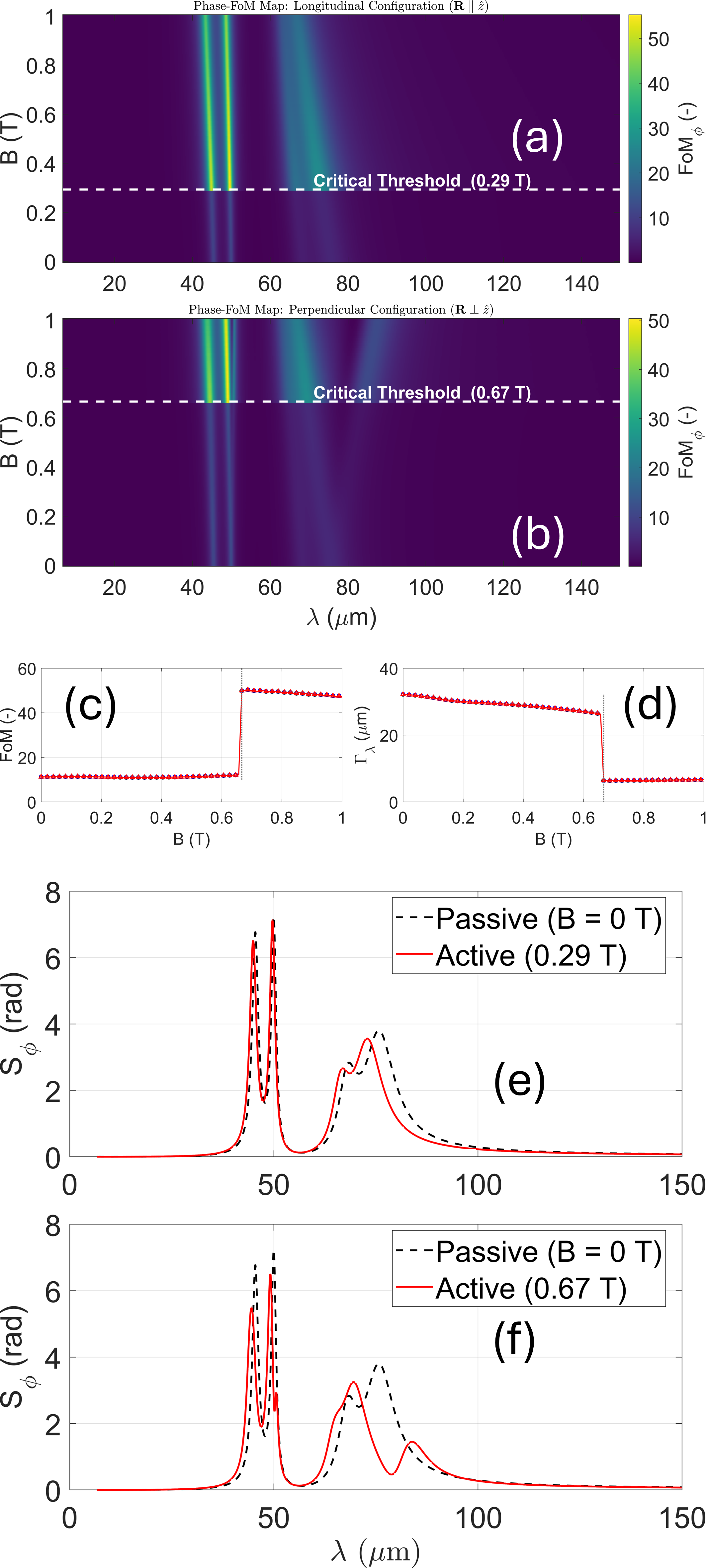}
\caption{(Color online) Evolution of the spectral phase-FoM and linewidth as a function of the magnetic field for a 100 nm $n\text{-InSb--}$ particle close to a small air bubble (10 nm), when the system is embedded in  biomimic. (a) [b] FoM colormap highlighting the sharp critical transition obtained at $0.29\text{ T}$ [$0.67\text{ T}$] for any wavelength under longitudinal [perpendicular] illumination. (c-d) Figure of Merit and linewidth at resonance vs. $B$ for three relevant values of gap when the illumination is longitudinal. These curves show the reverse trends between FoM and $\Gamma$. (e-f) Spectra of phase sensitivity vs. excitation wavelength for both illuminations, showing the spectral shift and peak narrowing when $B$ is off/on at the corresponding threshold value.}
\label{fig:2}
\end{figure}

Figure~\ref{fig:2} examines how increasing the magnetic bias drives abrupt regime transitions in the phase figure of merit ($\mathrm{FoM}_\phi$) and spectral linewidth ($\Gamma_\lambda$) for a $100\text{ nm}$ $n\text{-InSb}$ particle paired with a $10\text{ nm}$ air inclusion in a biological mimic background. This illustrative example intends to indicate how sensitive can the proposed system/methodology be to "background" perturbations like the appearance of a nearby small bubble in hydrogel or biological media. In the $\mathrm{FoM}_\phi$ colormaps [Figs.~\ref{fig:2}(a) and (b)], a distinct transition occurs at a critical field of $0.29\text{ T}$ under longitudinal illumination and $0.67\text{ T}$ under perpendicular illumination, above which high-$\mathrm{FoM}_\phi$ response along the resonant band becomes strongly pronounced.The field-dependent cuts at resonance [Figs.~\ref{fig:2}(c) and (d)] clarify the underlying mechanism: $\mathrm{FoM}_\phi$ undergoes an abrupt step increase right at the critical field while $\Gamma_\lambda$ drops sharply in an inverse trend. Physically, this lockstep behavior between $\mathrm{FoM}_\phi$ and $\Gamma_\lambda$ reflects magnetic-field-induced suppression of broadening and mode redistribution between coupled channels once cyclotron-driven magneto-optical coupling overcomes baseline detuning—an effect that requires a higher bias field in the perpendicular geometry than in the longitudinal. Comparing the phase sensitivity spectra in the passive ($B = 0\text{ T}$) and magnetically activated states [Figs.~\ref{fig:2}(e) and (f) for longitudinal and transversal configurations respectively] shows that crossing the threshold shifts the spectral peaks and reshapes their relative amplitudes and widths, providing an active magnetic mechanism to tune sensor selectivity.

In real-world biological or complex media (like aqueous hydrogels or biological mimics), static background variations, temperature drifts, or minor baseline fluctuations can cause continuous sensors to register false positives. Below the critical threshold ($B < B_{\text{jump}}$), the sensor exhibits a smooth, continuous, and muted response. Once the magnetic field crosses $B_{\text{jump}}$, the cooperative "ping-pong" feedback mechanism suddenly "switches on." This means the system naturally ignores background noise and only fires an amplified response when a true, targeted disruption (like a sub-wavelength air bubble) alters the near-field feedback symmetry. Remarkably, different target materials, permittivities ($\varepsilon_{r2}$), or inclusion sizes shift the exact value of $B_{\text{jump}}$. By reading where the threshold occurs across dual-axis illuminations, one can uniquely characterize and identify the target type rather than just measuring a general shift in wavelength. Instead of relying entirely on passive, fixed structural designs, the critical threshold gives an active, external control. One can dynamically tune the operating point using the magnetic field $B$, pushing the sensor right to the edge of the instability threshold to maximize sensitivity on demand.

Despite its ultra-small footprint ($10\text{ nm}$ diameter, a fraction of the operating terahertz wavelength), the air bubble is successfully detected through its strong modification of the local dyadic Green's tensor interactions. The presence of the low-index inclusion alters the local electrostatic/electrodynamic boundary conditions, triggering a cooperative feedback collapse that manifests as a distinct, measurable critical magnetic field threshold.
\begin{figure}[htbp]
	\centering
	\includegraphics[width=8.5cm,keepaspectratio]{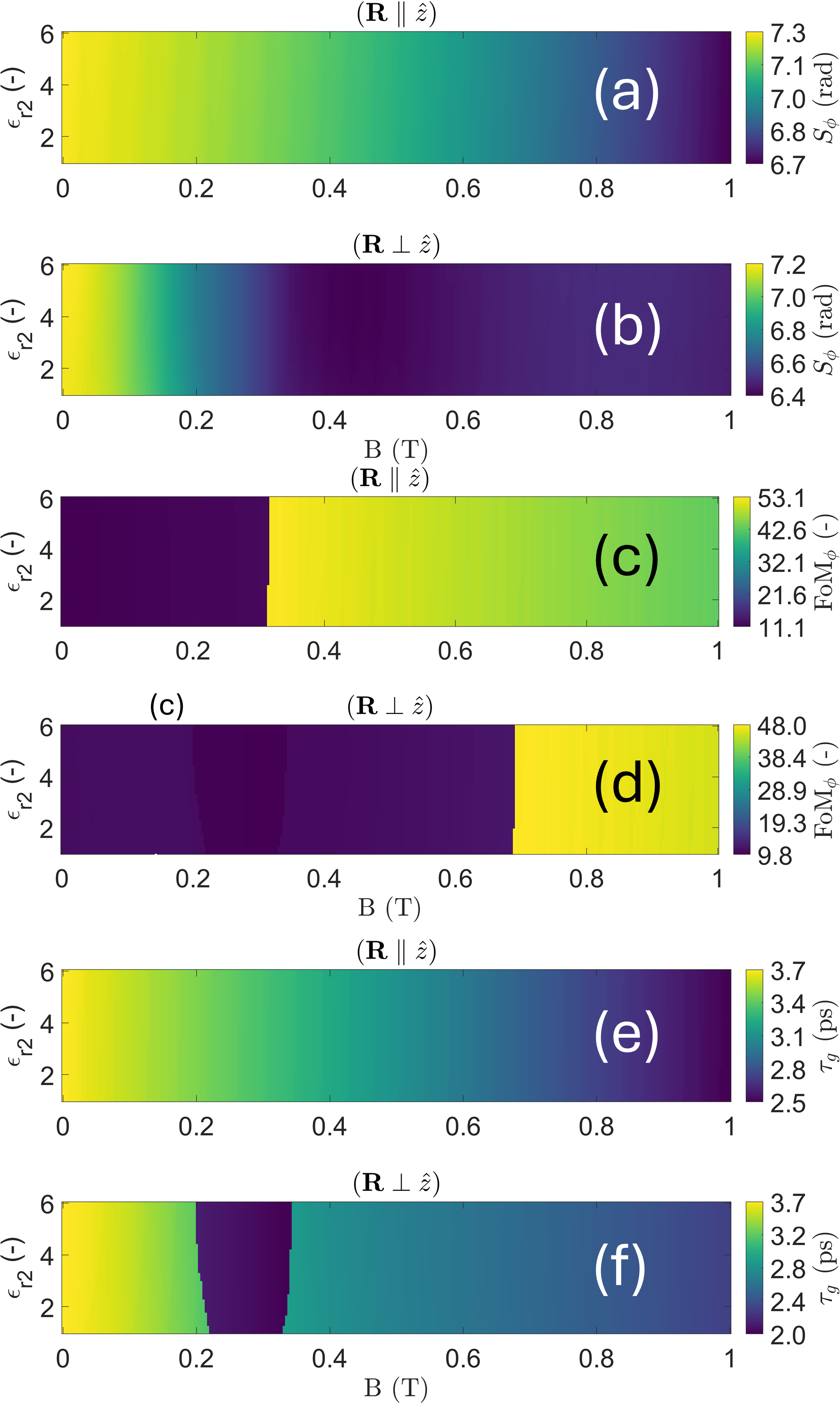}
	\caption{(Color online) Evolution of relevant magnetoplasmonic sensor variables as function of the magnetic field and the second particle's medium for a 100 nm $n\text{-InSb--}$ particle close to particle 2 (50 nm) with $gap=10$ nm, when the system is immersed in toluene ($\epsilon_{rb}=2.38$). (a,c,e) [b,d,f] colormaps for the heterodimer under longitudinal [perpendicular] illumination at the strongest magnetoplasmonic resonance wavelengths. (a,b) Phase sensitivity; (c,d) Figure of Merit (also showing sharp transitions). (e-f) group delay.}
	\label{fig:3}
\end{figure}
\subsection{Parameter-Space Evolution Across Partner Permittivity and Magnetic Bias}

To assess behavior across different particles and magnetic fields, Fig.~\ref{fig:3} maps $S_\phi$, $\mathrm{FoM}_\phi$, and group delay $\tau_g$ vs. $B \in [0, 1]\text{ T}$ and particle 2's permittivity $\varepsilon_{r2} \in [1, 6]$ for a $100\text{--}50\text{ nm}$ $n\text{-InSb}$/partner heterodimer ($10\text{ nm}$ gap) immersed in toluene ($\varepsilon_{rb} = 2.38$). Under longitudinal illumination [Figs.~\ref{fig:3}(a), (c), and (e)], $S_\phi$ and $\tau_g$ vary smoothly across the $(B, \varepsilon_{r2})$ plane, whereas $\mathrm{FoM}_\phi$ exhibits a sharp boundary along $B$ where quality and narrowing shift into a higher-efficiency regime over most of the $\varepsilon_{r2}$ range. Under perpendicular illumination [Figs.~\ref{fig:3}(b), (d), and (f)], a distinct intermediate-field region ($B \approx 0.2\text{--}0.35\text{ T}$) emerges in which $\tau_g$ dips noticeably [Fig.~\ref{fig:3}(f)] before $\mathrm{FoM}_\phi$ transitions sharply at higher magnetic field [Fig.~\ref{fig:3}(d)], while $S_\phi$ varies smoothly across $B$ [Fig.~\ref{fig:3}(b)]. Because group delay ($\tau_g = \mathrm{d}\phi/\mathrm{d}\omega$) reflects how rapidly the phase changes with frequency, this dip-and-recovery feature in $\tau_g$ indicates strong near-field interference as the magnetic field $B$ shifts the $n\text{-InSb}$ response relative to the dielectric partner. Mapping this two-dimensional parameter space helps identify operating windows where $\mathrm{FoM}_\phi$ remains elevated without tight geometric constraints.  

\subsection{Singular Sensitivity and Figure-of-Merit Spikes at Index Matching}

\begin{figure*}[htbp]
\centering
\includegraphics[width=\textwidth,keepaspectratio]{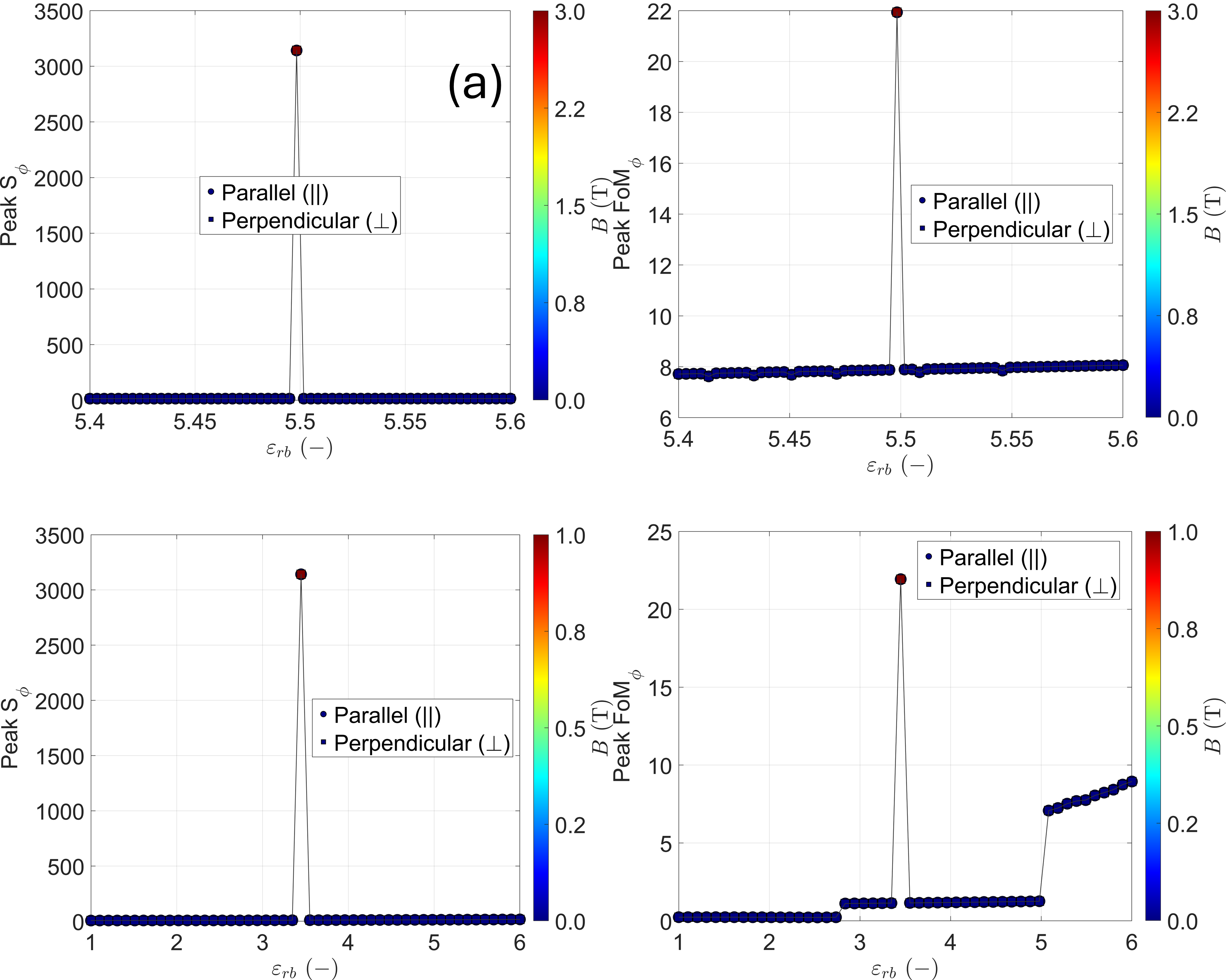}
\caption{(Color online) (a--d) 2D $xy$ performance curves displaying singular (a, c) phase sensitivity ($S_\phi > 3000$) and (b, d) Figure of Merit ($\mathrm{FoM}_\phi \approx 22$) spikes occurring precisely at the index-matching condition ($\epsilon_b = \epsilon_{p2} = 5.5$ for MgO; $\epsilon_b = 3.4$ for Si), where local dielectric contrast vanishes and the near-field feedback loop collapses.}
\label{fig:4}
\end{figure*}

At this point, another illustrating example is displayed through  Fig.~\ref{fig:4} with remarkable results for particle detection. This time, Fig.~\ref{fig:4} displays the sensing variables vs. the embedding medium's permittivity value while particle 2 is made of MgO [Si] (a-b; $\varepsilon_{r2}=5.5$) [(c-d; $\varepsilon_{r2}=3.4$)]. Whereas Figs.~\ref{fig:1}--\ref{fig:3} track continuous field and spectral tuning $\varepsilon_{r2}$, Fig.~\ref{fig:4} displays sharp, singular spikes in peak $S_\phi$ ($> 3000$) and peak $\mathrm{FoM}_\phi$ ($\approx 22$) when sweeping the background permittivity $\varepsilon_{rb}$ values. The colorbars on the right indicate the corresponding value used for the magnetic field. Narrow peaks appear near $\varepsilon_{rb} \approx 5.5$ for the $\mathrm{MgO}$ partner [top row] and near $\varepsilon_{rb} \approx 3.4$ for the $\mathrm{Si}$ partner [bottom row], alongside step-like transitions in the baseline $\mathrm{FoM}_\phi$ curve across $\varepsilon_{rb} \in [1, 6]$. These sharp features occur where local dielectric contrast and near-field feedback undergo a rapid phase/amplitude crossover or near-index-matching condition, causing the phase response to vary steeply over a narrow interval of $\varepsilon_{rb}$. In sensing applications, such singularities provide high local responsivity to small background variations near the transition point, while operating along a broader plateau offers wider dynamic range and greater stability.

\subsection{Modal Branch Fingerprinting for Background Permittivity Characterization}

\begin{figure}[htbp]
\centering
\includegraphics[width=8.5cm,keepaspectratio]{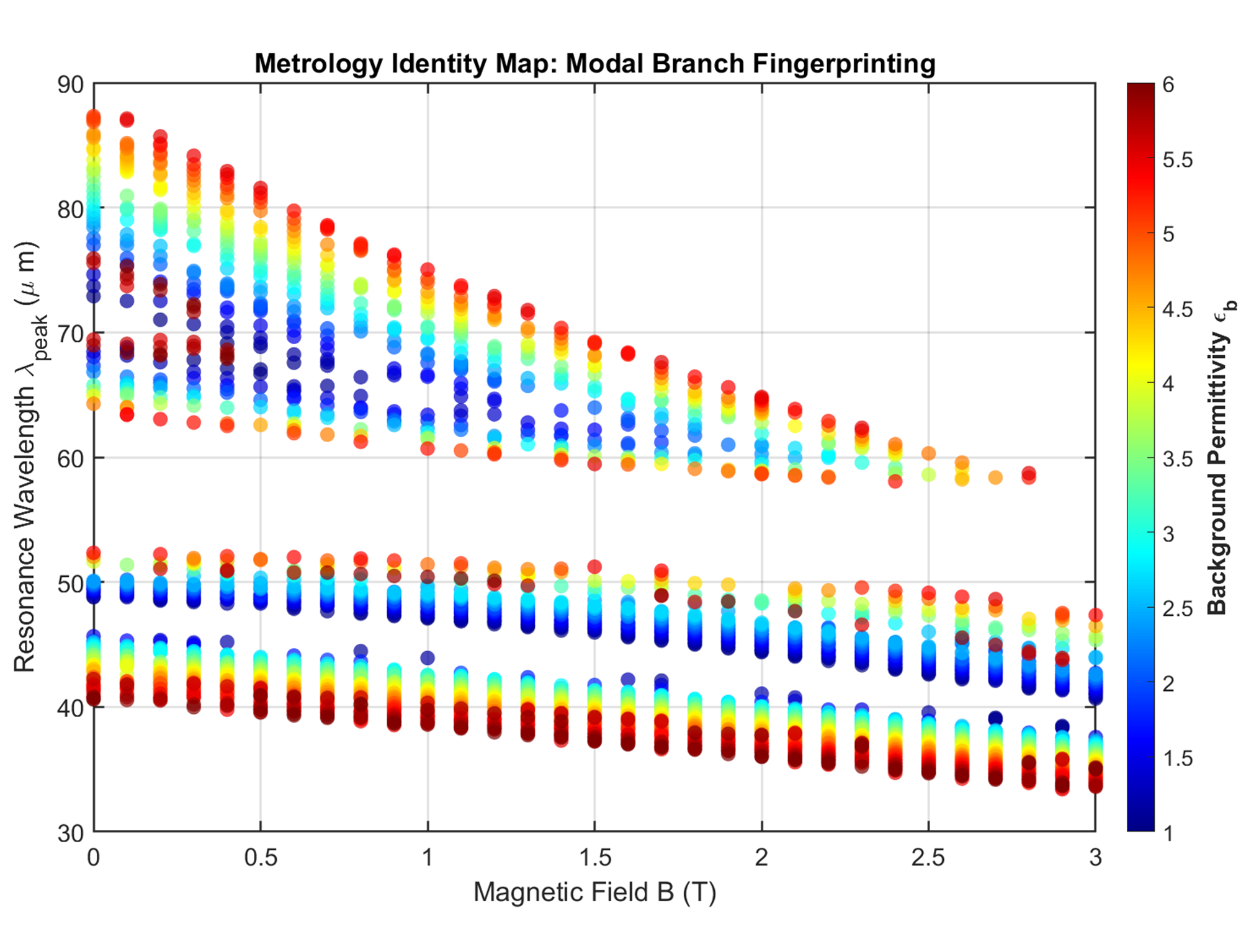}
\caption{(Color online) Map of multi-branch modal signatures ($\lambda_{\mathrm{peak}}$ versus magnetic field $B$ across background permittivities $\varepsilon_{rb}$, color scale) for a $100\text{--}50\text{ nm}$ $n\text{-InSb}/\mathrm{MgO}$ heterodimer with a $40\text{ nm}$ gap, highlighting the three main calibration regions across the spectrum.}
\label{fig:5}
\end{figure}

Finally, Fig.~\ref{fig:5} illustrates how multi-branch modal dispersion supports background medium characterization. Specifically, it plots the resonance peak wavelengths $\lambda_{\mathrm{peak}}$ versus the static field $B \in [0, 3]\text{ T}$ across background permittivities $\varepsilon_b \in [1, 6]$ for a $100\text{--}50\text{ nm}$ $n\text{-InSb}/\mathrm{MgO}$ heterodimer with a $40\text{ nm}$ gap. Three distinct modal/calibration regions emerge across the terahertz window—an upper band ($\lambda_{\mathrm{peak}} \approx 58\text{--}90\,\mu\mathrm{m}$), an intermediate band ($\lambda_{\mathrm{peak}} \approx 45\text{--}53\,\mu\mathrm{m}$), and a lower band ($\lambda_{\mathrm{peak}} \approx 33\text{--}46\,\mu\mathrm{m}$)—each shifting systematically with $\varepsilon_b$ and $B$. Rather than relying on a single resonance peak—which can become ambiguous when different $(\varepsilon_b, B)$ combinations yield similar $\lambda_{\mathrm{peak}}$ values—tracking the joint evolution across multiple modal branches under a swept magnetic field forms a two-dimensional spectral-magnetic signature. This multi-branch behavior thus offers a practical way to distinguish background permittivity variations from magnetic tuning across different media. 

Taken together, the modal branch map in Fig.~\ref{fig:5} highlights that coupling a magnetically tunable $n\text{-InSb}$ resonator to a dielectric partner under self-consistent feedback goes beyond conventional index matching techniques (e.g., by using chemicals/dilutions) or routine background metrology. In passive optics, matching the surrounding medium to a dielectric inclusion simply suppresses its local scattering without altering a broader coupled circuit. Here, however, near-field interaction between the field-shifted magneto-plasmonic mode of $n\text{-InSb}$ and the static resonance of the dielectric partner creates anti-crossing behavior and forbidden modal gaps (spanning the two spectral separations) that act as a direct barometer of interparticle coupling. Tuning the background permittivity toward index matching quenches the dielectric partner's local dipole moment, collapsing the coupled hybrid splitting back into a clean, single-particle trajectory while leaving the active $n\text{-InSb}$ resonance continuously steerable via the external magnetic field $B$. This interplay between "chemical"/dielectric contrast control and remote magnetic steering—together with sharp phase signatures—establishes a versatile route toward reconfigurable terahertz nanophotonics, dual-key optical encoding, and high-precision spectral readout.  

\section{Conclusion}

In summary, active $n\text{-InSb}$/dielectric heterodimers under terahertz illumination establish a versatile, reconfigurable platform that goes beyond passive index matching and conventional amplitude-based metrology. By leveraging branch-cut-free phase sensitivity ($S_\phi$) and the phase figure of merit ($\mathrm{FoM}_\phi$) rather than dissipative differential absorption or noise-limited mechanical forces, the coupled dimer resolves sharp magnetic-activation thresholds with concomitant linewidth narrowing, alongside singular response peaks near dielectric index matching. Crucially, self-consistent near-field coupling between the magnetically tunable $n\text{-InSb}$ sphere and the passive dielectric partner enables two-channel control over the modal landscape. Tuning the surrounding or partner permittivity governs local dielectric contrast and mode hybridization, collapsing coupled hybrid features and forbidden gaps into a cleaner single-particle-like response near index matching. Meanwhile, sweeping the static magnetic field $B$ continuously steers spectral resonances along multi-branch modal signatures. Although demonstrated here for a dimer under standing-wave excitation, the underlying supermatrix feedback formalism extends naturally to multi-particle assemblies—at the cost of richer modal characterization—and remains robust across illumination geometries. Together, these capabilities unlock high-contrast phase-singularity sensing, background permittivity profiling, and reconfigurable operation for biomedical diagnostics, dynamic terahertz optoelectronics, and dual-key optical encoding or cryptography.

\section*{Acknowledgements}

The author acknowledges the Instituto de Física Arroyo Seco (IFAS), the Faculty of Exact Sciences of the Universidad Nacional del Centro de la Provincia de Buenos Aires (UNICEN), and CONICET for providing the necessary facilities and institutional support to carry out this work.

\section*{Disclosures}

The author declares no conflicts of interest.

\section*{Data Availability Statement}

There are no publicly available research data or software supporting this manuscript. Requests for further information or data should be sent to the authors.

\end{document}